\documentclass[conference]{IEEEtran}
\IEEEoverridecommandlockouts
\usepackage{bm}
\usepackage{commath}
\usepackage{comment}
\usepackage{mathtools}
\usepackage{algorithm}
\usepackage[noend]{algpseudocode}
\usepackage{amsmath,amsthm,amssymb,amsfonts,mathrsfs}
\allowdisplaybreaks

\usepackage{float}
\usepackage{xcolor}
\usepackage{dcolumn}
\usepackage{caption}
\usepackage{makecell}
\usepackage{multirow}
\usepackage{graphicx}
\usepackage{subcaption}
\usepackage{tabularray}
\usepackage{stackengine}
\usepackage{pgfplots}
\pgfplotsset{compat=1.18}

\usepackage{url}
\usepackage{cite}
\usepackage{soul}
\usepackage{textcomp}
\usepackage{enumitem}
\usepackage{microtype}
\usepackage{anyfontsize}
\usepackage[euler]{textgreek}
\usepackage[hidelinks]{hyperref}

\theoremstyle{plain}

\newtheorem{proposition}{Proposition}

\newtheorem{objective}{Objective}

\theoremstyle{definition}
\newtheorem{example}{Example}
\newtheorem{definition}{Definition}

\newtheoremstyle{boldremark}
  {\topsep}{\topsep}{\normalfont}{}{\bfseries}{.}{.5em}
  {\thmname{#1}\thmnumber{ #2}\thmnote{ \textbf{(#3)}}}
\theoremstyle{boldremark}
\newtheorem{remark}{Remark}

\theoremstyle{remark}

\definecolor{riskchance}{HTML}{6C757D}
\definecolor{riskcvar}{HTML}{D55E00}
\definecolor{risktwostep}{HTML}{0072B2}

\def\BibTeX{{\rm B\kern-.05em{\sc i\kern-.025em b}\kern-.08em
    T\kern-.1667em\lower.7ex\hbox{E}\kern-.125emX}}

\newcommand{\cA}{\mathcal{A}}

\newcommand{\cC}{\mathcal{C}}

\newcommand{\cF}{\mathcal{F}}

\newcommand{\cL}{\mathcal{L}}

\newcommand{\cP}{\mathcal{P}}

\newcommand{\cX}{\mathcal{X}}

\newcommand{\cZ}{\mathcal{Z}}

\newcommand{\bbE}{\mathbb{E}}
\newcommand{\bbH}{\mathbb{H}}
\newcommand{\bbN}{\mathbb{N}}
\newcommand{\bbP}{\mathbb{P}}
\newcommand{\bbR}{\mathbb{R}}

\newcommand{\bmat}{\begin{bmatrix}}
\newcommand{\emat}{\end{bmatrix}}

\IfFileExists{dsfont.sty}{%
  \usepackage{dsfont}\newcommand{\indone}{\mathds{1}}}{%
  \newcommand{\indone}{\mathrm{1\!\!1}}}
\newcommand{\ind}[1]{\indone\!\left[#1\right]}

\begin{document}
\title{A Unified Approach to Risk-constrained Reinforcement Learning}

\author{Kai Ren, Tingting Ni, and Maryam Kamgarpour%
\thanks{Ren, Ni, and Kamgarpour are with the SYCAMORE Lab, \'Ecole Polytechnique F\'ed\'erale de Lausanne (EPFL), Switzerland (e-mail: {\tt kai.ren@epfl.ch; maryam.kamgarpour@epfl.ch}).}%
\thanks{This work is supported by ERC grant CONCISE, Grant Number 101232044.}%
}

\maketitle 
\begin{abstract}
We consider reinforcement learning in finite-horizon Markov decision processes under risk constraints. We show that any spectral risk-constrained problem can be conservatively reformulated as a standard constrained Markov decision process on an augmented state. In particular, we show that any spectral risk constraint with a finite-step spectrum can be reformulated as a constraint on an expected cost, and any other spectrum can be conservatively approximated by a finite-step spectrum. The approximation error vanishes as the number of steps goes to infinity. We illustrate the framework and compare the policies trained with different risk constraints on a robot navigation case study under actuation uncertainty.
\end{abstract}


\section{Introduction} \label{sec:introduction}
Autonomous systems increasingly operate in safety-critical applications under uncertainty. Autonomous cars share the road with vehicles and pedestrians whose future motion is uncertain. In such applications, a robot must complete its task, such as reaching a destination, while ensuring safety under uncertainty. This work therefore studies how a robot can limit the risk of safety violations in reinforcement learning.

Under uncertainty, the safety of a robot is described by a random loss, such as the severity of a collision. A risk measure maps this random loss to a real number. The expectation is the risk-neutral risk measure. However, it does not capture severe outcomes in the tail of the loss distribution. Risk-averse measures such as conditional value-at-risk (CVaR) originated in finance to quantify severe portfolio losses~\cite{ArtznerDelbaenEberHeath1999,RockafellarUryasev2002CVaR}. They were later applied in robotics~\cite{Majumdar2020RiskRobotics,Hakobyan2019CVaRMPC}. 

In stochastic optimal control, risk has been incorporated through chance constraints~\cite{Ono2015ChanceDP,Schmid2024JointChance} and through CVaR constraints~\cite{BauerleOtt2011,Chow2015CVaR}. In robot motion planning, open-loop methods compute a trajectory before execution under chance constraints~\cite{Wang2020NonGaussianCC,Ren2023ChanceGMM} and CVaR constraints~\cite{Lew2024RiskAverseTO}. However, they do not react to the realized uncertainty. Receding-horizon methods re-plan at every time step~\cite{Hakobyan2019CVaRMPC}. They react to the realized uncertainty but the online computation can be demanding for complex systems. Both classes of methods also require models or data of the uncertainty.

Reinforcement learning addresses these challenges by learning feedback policies from experience. The trained policy reacts to the realized uncertainty at a small online computational cost. Safe reinforcement learning commonly formulates constraints through a constrained Markov decision process~\cite{Altman1999CMDP}. Solution methods include Lagrangian methods~\cite{Tessler2019RCPO,Paternain2019StrongDuality,Ray2019SafeRLBenchmark} and trust-region methods~\cite{Achiam2017CPO}. These methods constrain the expected cumulative cost and are therefore risk-neutral.

Risk-constrained reinforcement learning replaces the expected cost with a risk measure that assigns larger weights to severe outcomes. CVaR is the most common choice. Existing methods either introduce an auxiliary variable from the variational form of CVaR \cite{Chow2018RiskConstrained,Zhang2024CVaRCPO} or estimate the risk with a distributional critic \cite{Yang2023WCSAC,Kim2023SDAC}. Spectral risk measures generalize CVaR by assigning weights to different quantiles of the loss distribution~\cite{Acerbi2002Spectral, BauerleGlauner2021}. Spectral risk constraints on the discounted cumulative cost over an infinite horizon have been studied with convergence guarantees in the tabular setting \cite{Kim2024SRCPO}. Under risk constraints, an optimal policy is in general history dependent~\cite{Zhang2024CVaRCPO,Ni2025}. Such policies take the whole trajectory as input, whose dimension grows with time. 

State augmentation addresses this difficulty. It adds to the state an auxiliary variable that summarizes the trajectory, such as the accumulated cost. It has been shown that an optimal policy is Markov in the augmented state~\cite{BauerleOtt2011,BauerleGlauner2021}. Risk-constrained reinforcement learning methods use this augmentation for chance constraints~\cite{Ni2025} and CVaR constraints~\cite{Zhang2024CVaRCPO}.

Most existing risk-constrained reinforcement learning methods constrain a cumulative cost~\cite{Chow2018RiskConstrained,Zhang2024CVaRCPO,Kim2024SRCPO}. However, a cumulative cost does not capture stage-wise constraints such as collision avoidance. For chance constraints, state augmentation captures stage-wise constraints~\cite{Schmid2024JointChance,Ni2025} and yields a constrained Markov decision process. In this work, we extend this approach to spectral risk constraints, which weight the quantiles of the loss by a nondecreasing function called the spectrum. Chance and CVaR constraints are special cases of spectral risk constraints with a finite-step spectrum.

Our main contributions lie in the reformulation of risk constraints in finite-horizon Markov decision processes.
\begin{itemize}[leftmargin=1.1em,itemsep=1pt,topsep=2pt]
\item We show that a spectral risk constraint with a finite-step spectrum can be reformulated as a constraint on an expected cost of the augmented state (Proposition~\ref{prop:step}).
\item We show that any spectral risk constraint can be conservatively approximated by a constraint on an expected cost. We construct this approximation with a finite-step spectrum. The conservatism of the approximation vanishes as the number of steps goes to infinity (Proposition~\ref{prop:approx}).
\item We apply the framework to robot navigation under actuation uncertainty and compare various risk constraints.
\end{itemize}

\section{Risk-constrained Markov decision processes}
\label{sec:risk}

In this section, we consider a finite-horizon Markov decision process with a risk constraint on a safety loss. We first introduce the background on risk measures and the risk-constrained Markov decision process. 

\subsection{Risk measures}
\label{sec:risk-measures}

Let $(\Omega,\cF,\bbP)$ be a probability space. A loss is a random variable $L:\Omega\to[0,\infty)$~\cite{Majumdar2020RiskRobotics}. A loss measures the amount of constraint violation, and is therefore considered to be nonnegative throughout this work. Let $\cL$ denote the class of nonnegative random losses with finite expectation. A risk measure is a functional
\(
\rho:\cL\to\bbR
\)
that assigns a real number $\rho(L)$ to each $L\in\cL$. We first define the common risk measures: value-at-risk and the conditional value-at-risk. We then show that they can be unified by spectral risk measures.

\begin{definition}[Value-at-risk and chance constraint]
\label{def:var}
The value-at-risk (VaR) of $L$ at level $\alpha\in(0,1)$ is
\[
\operatorname{VaR}_\alpha(L):=\min\{t\in\bbR:\bbP(L\le t)\ge \alpha\}.
\]
The constraint $\operatorname{VaR}_\alpha(L)\le\beta$ is equivalent to the chance constraint $\bbP(L\le\beta)\ge\alpha$.
\end{definition}

\begin{definition}[Conditional value-at-risk]
\label{def:cvar}
For $\alpha\in[0,1)$, the conditional value-at-risk (CVaR) of $L$ is
{\small
\begin{equation}
\operatorname{CVaR}_\alpha(L):=\frac{1}{1-\alpha}\int_\alpha^1\operatorname{VaR}_u(L)\,du = \min_{\eta\ge0}\Bigl\{\eta+\frac{\bbE[(L-\eta)_+]}{1-\alpha}\Bigr\},
\label{eq:cvar-variational}
\end{equation}}

\noindent
where $(r)_+:=\max\{r,0\}$. Here, $\eta$ is a threshold on the loss, and $(L-\eta)_+$ is the excess of the loss above it. The minimum in \eqref{eq:cvar-variational} is attained at $\eta^*=\operatorname{VaR}_\alpha(L)$.  
\end{definition}

\begin{figure}[t]
\centering
\begin{tikzpicture}
\begin{axis}[
  width=\columnwidth, height=3.0cm,
  xlabel={$u$}, xlabel style={yshift=4pt}, ylabel={$\phi(u)$},
  xmin=0, xmax=1, ymin=0, ymax=5.6,
  xtick={0,0.5,1}, xticklabels={$0$,$1/2$,$1$}, ytick={0,1,2,5},
  label style={font=\normalsize},
  tick label style={font=\small},
  legend style={font=\small, draw=none, fill=none, at={(0.5,1.03)}, anchor=south, legend columns=2, /tikz/every even column/.append style={column sep=6pt}},
  legend image code/.code={\draw[mark repeat=2,mark phase=2,#1] plot coordinates {(0cm,0cm) (0.4cm,0cm) (0.8cm,0cm)};},
  legend image post style={line width=1.4pt},
]
\addplot[const plot, thick, riskcvar] coordinates {(0,0) (0.8,5) (1,5)};
\addlegendentry{$\operatorname{CVaR}_{0.8}$}
\addplot[thick, black, domain=0:1, samples=50] {2*x};
\addlegendentry{$\phi_{\mathrm{lin}}(u)=2u$}
\addplot[const plot, thick, dashed, risktwostep] coordinates {(0,1) (0.5,2) (1,2)};
\addlegendentry{$\phi_{\mathrm{2step}}$}
\addplot[thick, densely dotted, riskchance] coordinates {(0,1) (1,1)};
\addlegendentry{chance, $\phi(u)=1$}
\end{axis}
\end{tikzpicture}
\caption{Spectra of the chance constraint (dotted), $\operatorname{CVaR}_{0.8}$ (orange), and $\phi_{\mathrm{lin}}$ (black). The two-step spectrum $\phi_{\mathrm{2step}}$ (dashed) overestimates $\phi_{\mathrm{lin}}$.}
\label{fig:spectra}
\end{figure}
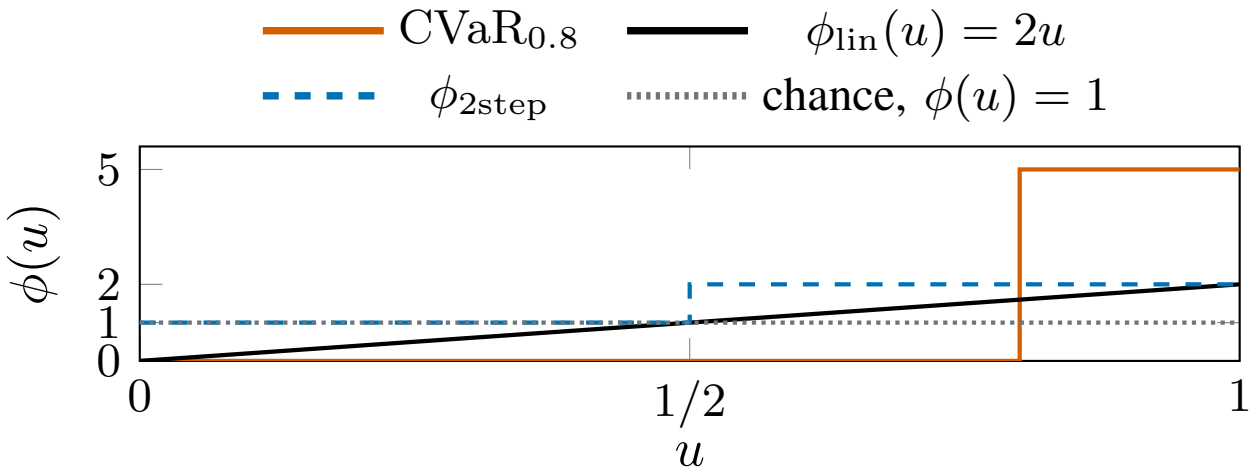

CVaR averages the quantiles above a level $\alpha$ with equal weight. As shown in Figure~\ref{fig:spectra}, the CVaR weights only the losses above the $80\%$-quantile. Spectral risk measures generalize CVaR by weighting the quantiles with a spectrum \cite{Acerbi2002Spectral}.

\begin{definition}[Spectral risk measure \cite{Acerbi2002Spectral}]
\label{def:spectral}
Given a nondecreasing function $\phi:[0,1]\to[0,\infty)$, referred to as the spectrum,\footnote{In~\cite{Acerbi2002Spectral}, the spectrum is also required to satisfy $\int_0^1\phi(u)\,du=1$. We do not impose this normalization, as will be explained later in Section~\ref{sec:approx}.} the spectral risk measure of $L$ is
\[
\rho_\phi(L):=\int_0^1\phi(u)\operatorname{VaR}_u(L)\,du.
\]
\end{definition}

The spectrum $\phi(u)$ is the weight on the $u$-quantile of $L$. Spectral risk measures contain the most common risk constraints such as chance and CVaR constraints.

Throughout the paper, we use the chance constraint and the CVaR constraint as a running example. First, we show that both constraints can be written as spectral risk constraints.

\begin{example}[Chance and CVaR constraints as spectral risk]
\label{ex:running}
\leavevmode
\begin{itemize}[leftmargin=1.1em,itemsep=1pt,topsep=2pt]
\item \emph{Chance constraint.} Let $L\in\{0,1\}$ indicate a safety violation. The violation probability is $\bbP(L=1)=\bbE[L]$. A chance constraint $\bbP(L=1)\le1-\alpha$ is equivalent to $\rho_\phi(L)\le1-\alpha$ with a constant spectrum $\phi(u)=1$.
\item \emph{CVaR constraint.} For a general loss $L$, Definition~\ref{def:cvar} gives $\operatorname{CVaR}_\alpha(L)=\rho_\phi(L)$ with the spectrum $\phi(u)=\ind{u\ge\alpha}/(1-\alpha)$.
\end{itemize}
\end{example}

The spectra of the chance and CVaR constraints are shown in Figure~\ref{fig:spectra}. The chance constraint has a constant spectrum. The CVaR spectrum assigns zero weight to the losses below the $\alpha$-quantile of $L$. It weights only the losses above the $\alpha$-quantile. 

Next, we consider these risk measures as constraints in Markov decision processes.

\subsection{Markov decision processes with risk constraints}
\label{sec:mdp}

Consider a finite-horizon Markov decision process $\{\cX,\cA,T,P,\mu_0\}$ with state space $\cX$, action space $\cA$, horizon $T\in\bbN$, transition kernel $P(x'\mid x,a)$, and initial distribution $\mu_0$. Let $\bbH_t:=(\cX\times\cA)^t\times\cX$ be the space of trajectories up to time $t$, with elements $h_t:=(x_0,a_0,\ldots,x_{t-1},a_{t-1},x_t)$. Let $\cP(\cA)$ denote the set of probability distributions on $\cA$. A policy $\bm\pi:=\{\pi_t\}_{t=0}^{T-1}$ is a sequence of stochastic kernels. We distinguish two classes of policies.
\begin{itemize}[leftmargin=1.1em,itemsep=1pt,topsep=2pt]
\item \emph{History-dependent policy}: $\pi_t:\bbH_t\to\cP(\cA)$. The action distribution depends on the trajectory $h_t$.
\item \emph{Markov policy}: $\pi_t:\cX\to\cP(\cA)$. The action distribution depends only on the current state $x_t$.
\end{itemize}
Markov policies are preferred in practice. Their input has a fixed dimension, while the trajectory grows with $t$.

For stage rewards $r_t:\cX\times\cA\to\bbR$ and a terminal reward $r_T:\cX\to\bbR$, let $V_r(\bm\pi):=\bbE_{\mu_0}^{\bm\pi}[\sum_{t=0}^{T-1}r_t(x_t,a_t)+r_T(x_T)]$. 

We consider safety defined by a constraint function $b:\cX\times\cA\to\bbR$. A state-action pair $(x,a)$ is safe if $b(x,a)\le0$. 
A given trajectory $h_T\in\bbH_T$ is safe if $b(x_t,a_t)\le0$ for all $t=0,\ldots,T-1$. The set of safe trajectories is denoted as
\(
\cC:=\{h_T\in\bbH_T:b(x_t,a_t)\le0,\ \forall t=0,\ldots,T-1\}.
\)

A loss function $\ell:\bbH_T\to[0,\infty)$ assigns a loss to each trajectory. Under a policy $\bm\pi$, the trajectory $h_T$ is random with distribution $\bbP_{\mu_0}^{\bm\pi}$. The loss $L^{\bm\pi}:=\ell(h_T)$ is thus a random variable. A risk constraint is $\rho(L)\le\beta$ for a risk measure $\rho$ and a bound $\beta\in\bbR$. We illustrate these concepts with the running example. 

\smallskip
\noindent\textbf{Example~\ref{ex:running}} (continued, chance and CVaR constraints in Markov decision processes).
\begin{itemize}[leftmargin=1.1em,itemsep=1pt,topsep=2pt]
\item \emph{Chance constraint.} Consider a loss that indicates whether the trajectory is unsafe, $\ell(h_T)=1-\ind{h_T\in\cC}$. The chance constraint $\bbP_{\mu_0}^{\bm\pi}(L=1)\le1-\alpha$ is a risk constraint that requires the trajectory to be safe with probability at least $\alpha$.

\item \emph{CVaR constraint.} Consider a loss that measures the largest violation along the trajectory, $\ell(h_T)=\max_{t=0}^{T-1}(b(x_t,a_t))_+$. The CVaR constraint $\operatorname{CVaR}_\alpha(L)\le\beta$ bounds the expectation of $L$ over its upper $1-\alpha$ tail.
\end{itemize}

The risk-constrained stochastic optimal control problem is \vspace{-1mm}
\begin{equation}
\max_{\bm\pi}\ V_r(\bm\pi)\quad\text{s.t.}\quad\rho(L^{\bm\pi})\le\beta,
\label{eq:risk-problem}
\end{equation} \vspace{-1mm}
where the risk $\rho(L^{\bm\pi})$ depends on the policy through the distribution of the trajectory.

The main challenge with Problem~\eqref{eq:risk-problem} is that, in contrast to problems with a constraint on an expected cost, its optimal policy is in general history-dependent~\cite[Example~2.3]{Ni2025}. Our goal is to reformulate the risk constraint in Problem~\eqref{eq:risk-problem} as a constraint on an expected cost. 

\section{Reformulating risk constraints as expected cost constraints}
\label{sec:reform} 

It is known that a constrained Markov decision process, with constraints on expected costs, admits an optimal Markov policy~\cite{Altman1999CMDP}. Moreover, reinforcement learning algorithms with theoretical guarantees are well studied for constrained Markov decision processes~\cite{Achiam2017CPO,Tessler2019RCPO,Paternain2019StrongDuality}. Thus, we pursue the following objective throughout this section.
\begin{objective}
\label{obj:reform}
Develop conditions on the risk measure $\rho$ under which the risk-constrained problem~\eqref{eq:risk-problem} can be reformulated as the following constrained Markov decision process
\begin{equation}
\max_{\hat{\bm\pi}}\ V_r(\hat{\bm\pi})\quad\textup{s.t.}\quad V_c(\hat{\bm\pi})\le\beta,
\label{eq:value-problem}
\end{equation}
\noindent on a suitable augmented state space $\hat\cX$. A policy on this space is $\hat{\bm\pi}=\{\hat\pi_t\}_{t=0}^{T-1}$ with $\hat\pi_t:\hat\cX\to\cP(\cA)$. The expected cost is $V_c(\hat{\bm\pi}):=\bbE_{\hat\mu_0}^{\hat{\bm\pi}}[\sum_{t=0}^{T-1}c_t(\hat x_t,a_t)+c_T(\hat x_T)]$ for stage costs $c_t:\hat\cX\times\cA\to\bbR$ and a terminal cost $c_T:\hat\cX\to\bbR$.
\end{objective}

Chance constraints~\cite{Ni2025} and CVaR constraints~\cite{Chow2018RiskConstrained} are known to admit such a reformulation from \eqref{eq:risk-problem} to \eqref{eq:value-problem}. Their reformulations rely on state augmentation. The idea is that an auxiliary state $z_t\in\cZ$ summarizes the safety of the trajectory up to time $t$. An example is whether the trajectory has stayed safe. With the augmented state $\hat x_t:=(x_t,z_t)\in\hat\cX:=\cX\times\cZ$, the loss in~\eqref{eq:risk-problem} that depends on the whole trajectory is equivalent to a loss that depends only on the terminal augmented state, that is $L=\ell(h_T)=\hat\ell(\hat x_T)$.

In the rest of this section, we unify these reformulations through spectral risk measures. We show in Proposition~\ref{prop:step} that a spectral risk constraint with a finite-step spectrum admits a reformulation from~\eqref{eq:risk-problem} to~\eqref{eq:value-problem}. We show in Proposition~\ref{prop:approx} that any other spectral risk constraint can be conservatively approximated by a finite-step spectrum, and thus admits the same reformulation.

\begin{table*}[t]
\centering
\small
\setlength{\tabcolsep}{3.5pt}
\renewcommand{\arraystretch}{1.2}
\caption{Examples of spectral risk constraints reformulated as constraints on an expected terminal cost.}
\label{tab:spectral}
\begin{tabular}{l|l|c|l|l|l}
\hline
\textbf{Risk constraint} & \textbf{Spectrum \boldmath $\phi(u)$} & \textbf{\boldmath $K$} & \textbf{Augmented state \boldmath $z_T$} & \textbf{Loss \boldmath $\hat\ell(\hat x_T)$} & \textbf{Terminal cost \boldmath $c_{\bm\eta}(\hat x_T)$}\\
\hline
Chance, $\bbP(L=1)\le1-\alpha$ & $1\cdot\ind{u\ge0}$ & $1$ & $\prod_{t=0}^{T-1}\ind{b(x_t,a_t)\le0}$ & $1-z_T$ & $1\cdot\bigl[(1-0)\eta_1+(\hat\ell(\hat x_T)-\eta_1)_+\bigr]$\\
\hline
$\operatorname{CVaR}_\alpha(L)\le\beta$ & $\frac{1}{1-\alpha}\ind{u\ge\alpha}$ & $1$ & $\max_{t=0}^{T-1}(b(x_t,a_t))_+$ & $z_T$ & $\frac{1}{1-\alpha}\bigl[(1-\alpha)\eta_1+(\hat\ell(\hat x_T)-\eta_1)_+\bigr]$\\
\hline
$\rho_\phi(L)\le\beta$, $K$-step & $\sum_{k=1}^Kw_k\ind{u\ge\alpha_k}$ & $K$ & $\max_{t=0}^{T-1}(b(x_t,a_t))_+$ & $z_T$ & $\sum_{k=1}^Kw_k\bigl[(1-\alpha_k)\eta_k+(\hat\ell(\hat x_T)-\eta_k)_+\bigr]$\\
\hline
\end{tabular}
\end{table*}

\subsection{Tractable reformulation of spectral risk constraints}
\label{sec:reformulation}

Spectral risk measures are a general class of risk measures that include the chance and CVaR constraints. We show that a spectral risk constraint on the terminal loss can be reformulated as a constraint on an expected cost when its spectrum is a finite step function, defined as follows.

\begin{definition}[Finite step function]
\label{def:step}
A function $\phi:[0,1]\to[0,\infty)$ is a $K$-step function if
\begin{equation}
\phi(u)=\textstyle\sum_{k=1}^Kw_k\ind{u\ge\alpha_k},
\label{eq:step}
\end{equation}
where $w_k\ge0$ and $\alpha_k\in[0,1)$ for all $k=1,\ldots,K$. The level $\alpha_k$ is the location of the $k$-th step, and $w_k$ is the increase of $\phi$ at this step.
\end{definition}

The following proposition shows that a spectral risk constraint with a $K$-step spectrum can be conservatively reformulated as a constraint on an expected cost. To apply this reformulation, we first define the following.\footnote{In this work, for $K$-step spectra, we choose the auxiliary state $z_t$ to record the largest violation along the trajectory. We set $f_0(x_0)=0$, $f(z_t,x_t,a_t)=\max\{z_t,(b(x_t,a_t))_+\}$, and $L = \hat\ell(\hat x_T)=z_T$. Other dynamics and terminal losses can be chosen based on the application. For example, one can also define a cumulative loss along the trajectory by setting $f_0(x_0)=0$, $f(z_t,x_t,a_t)=z_t+(b(x_t,a_t))_+$, and thus $L=\hat\ell(\hat x_T)=z_T =\sum_{t=0}^{T-1}(b(x_t,a_t))_+$.}
\begin{itemize}[leftmargin=1.1em,itemsep=1pt,topsep=2pt]
\item An auxiliary state $z_t\in\cZ$ with initial value $z_0=f_0(x_0)$ and dynamics $z_{t+1}=f(z_t,x_t,a_t)$, where $f_0:\cX\to\cZ$ and $f:\cZ\times\cX\times\cA\to\cZ$.
\item A terminal loss $\hat\ell:\hat\cX\to[0,\infty)$ such that $L=\hat\ell(\hat x_T)$.
\item A $K$-step function $\phi$ as in~\eqref{eq:step}.
\item Arbitrary thresholds $\bm\eta\in\bbR^K$ with $\bm\eta\ge0$.
\end{itemize}

\begin{proposition}
\label{prop:step}
Given $z_t$, $\hat\ell$, $\phi$ and $\bm\eta$ defined above, the spectral risk constraint can be conservatively reformulated by \[V_{c_{\bm\eta}}(\hat{\bm\pi})\le\beta \implies \rho_\phi(L)\le\beta,\]
where $c_{\bm\eta}(\hat x_T)=\sum_kw_k\bigl[(1-\alpha_k)\eta_k+(\hat\ell(\hat x_T)-\eta_k)_+\bigr]$ is known given $\hat\ell$, $\phi$ and $\bm\eta$. This terminal cost penalizes the excess of the loss over the thresholds. The reformulation is exact at $\bm\eta^\star$ with $\eta_k^\star=\operatorname{VaR}_{\alpha_k}(L)$ for all $k=1,\ldots,K$.
\end{proposition}
\begin{proof}
Fix $\bm\eta\ge0$ and suppose $V_{c_{\bm\eta}}(\hat{\bm\pi})\le\beta$. Since $L=\hat\ell(\hat x_T)$, the definition of $c_{\bm\eta}$ gives
\[
\begin{aligned}
V_{c_{\bm\eta}}(\hat{\bm\pi})&=\bbE_{\hat\mu_0}^{\hat{\bm\pi}}[c_{\bm\eta}(\hat x_T)]=\sum_{k=1}^Kw_k\,\bbE\bigl[(1-\alpha_k)\eta_k+(L-\eta_k)_+\bigr].
\end{aligned}
\]
Since $w_k\ge0$, the definition of CVaR~\eqref{eq:cvar-variational} bounds the $k$-th term from below,
\[
\begin{aligned}
w_k\,\bbE\bigl[(1-\alpha_k)\eta_k+(L-\eta_k)_+\bigr]&\ge w_k(1-\alpha_k)\operatorname{CVaR}_{\alpha_k}(L)\\
&=w_k\int_{\alpha_k}^1\operatorname{VaR}_u(L)\,du.
\end{aligned}
\]
Equality holds at $\eta_k=\operatorname{VaR}_{\alpha_k}(L)$, where the minimum in~\eqref{eq:cvar-variational} is attained. Summing over $k$ and using~\eqref{eq:step} gives
\[
V_{c_{\bm\eta}}(\hat{\bm\pi})\ge\sum_{k=1}^Kw_k\int_{\alpha_k}^1\operatorname{VaR}_u(L)\,du=\rho_\phi(L).
\]
Hence $\rho_\phi(L)\le V_{c_{\bm\eta}}(\hat{\bm\pi})\le\beta$. At $\bm\eta^\star$, $V_{c_{\bm\eta^\star}}(\hat{\bm\pi})=\rho_\phi(L)$, and $V_{c_{\bm\eta^\star}}(\hat{\bm\pi})\le\beta$ holds if and only if $\rho_\phi(L)\le\beta$.
\end{proof}

Proposition~\ref{prop:step} addresses Objective~\ref{obj:reform} by showing that a spectral risk-constrained Markov decision process with a finite-step spectrum can be conservatively reformulated as \eqref{eq:value-problem}. In Section~\ref{sec:approx}, we use this result to approximate any spectral risk-constrained Markov decision process.


As examples, we show that chance and CVaR constraints correspond to finite-step spectra and can be reformulated as constraints on the expected cost of an augmented state. Table~\ref{tab:spectral} summarizes these examples.

\smallskip
\noindent\textbf{Example~\ref{ex:running}} (continued, reformulating chance and CVaR constraints as constraints on an expected cost).
\begin{itemize}[leftmargin=1.1em,itemsep=1pt,topsep=2pt]
\item \emph{Chance constraint \cite{Ni2025}.} Set the augmented state to an indicator of whether the trajectory has stayed safe,
\begin{equation}
z_0=1,\qquad z_{t+1}=z_t\ind{b(x_t,a_t)\le0}.
\label{eq:chance-augmentation}
\end{equation}
Let $\hat\ell(\hat x_T)=1-z_T$. The spectrum $\phi(u)=1$ is a single step $w_1=1$ at $\alpha_1=0$. With the threshold $\eta_1=0$, the cost is $c_{\bm\eta}(\hat x_T)=1-z_T$. Hence, for $c(\hat x_T)=1-z_T$,
\[
\bbP_{\mu_0}^{\bm\pi}(\cC)\ge\alpha
\iff V_c(\hat{\bm\pi})\le1-\alpha.
\]
\item \emph{CVaR constraint.} Set the augmented state to the largest violation along the trajectory,
\begin{equation}
z_0=0,\qquad z_{t+1}=\max\{z_t,(b(x_t,a_t))_+\}.
\label{eq:cvar-augmentation}
\end{equation}
Let $\hat\ell(\hat x_T)=z_T$. The spectrum of $\operatorname{CVaR}_\alpha$ is a single step $w_1=1/(1-\alpha)$ at $\alpha$. For every threshold $\eta_1\ge0$, Proposition~\ref{prop:step} gives the terminal cost $c_{\bm\eta}(\hat x_T)=\frac{1}{1-\alpha}\bigl[(1-\alpha)\eta_1+(\hat\ell(\hat x_T)-\eta_1)_+\bigr]$ and
\[
V_{c_{\bm\eta}}(\hat{\bm\pi})\le\beta\implies\operatorname{CVaR}_\alpha(L)\le\beta.
\]
\end{itemize}

In contrast to the above examples, not all spectral risk measures have a finite-step spectrum. In the next subsection, we show that any spectral risk measure can be conservatively approximated by a finite-step spectrum.

\subsection{Constructing a conservative step approximation}
\label{sec:approx}
In this subsection, we consider the case when a spectral risk measure does not have a finite-step spectrum, for example $\phi_{\mathrm{lin}}(u)=2u$ shown in Figure~\ref{fig:spectra}. In this case, Proposition~\ref{prop:step} does not apply. We show that such spectral risk constraints can be enforced conservatively through a finite-step approximation.

To tractably reformulate such spectral risk constraints, we bound the spectrum $\phi$ from above by a finite-step function, for which Proposition~\ref{prop:step} applies.\footnote{Since this $K$-step overapproximation $\bar\phi_K$ lies above $\phi$, its integral is in general larger than that of $\phi$. It thus violates the standard normalization $\int_0^1\phi(u)\,du=1$ condition~\cite{Acerbi2002Spectral} even if $\phi$ satisfies it. Hence, we do not impose this normalization in Definition~\ref{def:spectral}.} The following proposition constructs such a step function for any spectrum and shows that the approximation error vanishes as the number of steps grows.

\begin{proposition}
\label{prop:approx}
Let $\rho_\phi$ be any spectral risk measure and $K\ge1$. Define
\begin{equation}
\bar\phi_K(u):=\begin{cases}
\phi(1/K), & 0\le u<1/K,\\
\phi(2/K), & 1/K\le u<2/K,\\
\quad\vdots & \quad\vdots\\
\phi(1), & (K-1)/K\le u\le1.
\end{cases}
\label{eq:upper-step}
\end{equation}
The following results hold.
\begin{enumerate}[label=(\alph*), font=\upshape, leftmargin=*, itemsep=1pt, topsep=2pt]
\item For all thresholds $\bm\eta\ge0$, the expected cost constraint of Proposition~\ref{prop:step} for $\bar\phi_K$ satisfies
\[
  V_{c_{\bm\eta}}(\hat{\bm\pi})\le\beta\implies \rho_{\bar\phi_K}(L) \le \beta \implies \rho_\phi(L)\le\beta.
\]
\item The approximation error vanishes asymptotically. That is, $\rho_{\bar\phi_K}(L)\to\rho_\phi(L)$ as $K\to\infty$.
\item If the loss is bounded, the approximation error shrinks at the rate $1/K$. That is, if $L\le\bar L$ for some $\bar L\ge0$, then $\rho_{\bar\phi_K}(L)-\rho_\phi(L)\le\bigl(\phi(1)-\phi(0)\bigr)\bar L/K$.
\end{enumerate}
\end{proposition}
\begin{proof}
(a) Let $I_k$ be the $k$-th interval $[(k-1)/K, k/K]$ in~\eqref{eq:upper-step}. By definition, $\bar\phi_K$ is a $K$-step function and $\bar\phi_K(u)=\phi(k/K)\ge\phi(u)$ for $u\in I_k$. Since $\operatorname{VaR}_u(L)\ge0$, we have $\rho_\phi(L)\le\rho_{\bar\phi_K}(L)$, so $\rho_{\bar\phi_K}(L)\le\beta\implies\rho_\phi(L)\le\beta$. Based on Proposition~\ref{prop:step}, $V_{c_{\bm\eta}}(\hat{\bm\pi})\le\beta\implies\rho_{\bar\phi_K}(L)\le\beta$, and hence (a) holds.

(b) On interval $I_k$, $0\le\bar\phi_K-\phi\le\Delta_k:=\phi(k/K)-\phi((k-1)/K)$. Since $\operatorname{VaR}_u(L)$ is nondecreasing in $u$, $\int_{I_k}\operatorname{VaR}_u(L)\,du\le\int_{I_K}\operatorname{VaR}_u(L)\,du$. Hence
\[
\begin{aligned}
\rho_{\bar\phi_K}(L)-\rho_\phi(L)&\le\textstyle\sum_k\Delta_k\int_{I_k}\operatorname{VaR}_u(L)\,du\\
&\le\bigl(\phi(1)-\phi(0)\bigr)\textstyle\int_{I_K}\operatorname{VaR}_u(L)\,du.
\end{aligned}
\]
The last integral tends to $0$ as $K\to\infty$ since $\int_0^1\operatorname{VaR}_u(L)\,du=\bbE[L]<\infty$. Hence $\rho_{\bar\phi_K}(L)\to\rho_\phi(L)$.

(c) If $L\le\bar L$, then $\operatorname{VaR}_u(L)\le\bar L$ for all $u$. Since $I_K$ has length $1/K$, the bound in (b) gives $\rho_{\bar\phi_K}(L)-\rho_\phi(L)\le\bigl(\phi(1)-\phi(0)\bigr)\bar L/K$. 
\end{proof}


Proposition~\ref{prop:approx} shows that any spectral risk constraint admits a conservative finite $K$-step function approximation. Overall, any spectral risk-constrained Markov decision process can be conservatively reformulated as Problem~\eqref{eq:value-problem}.

\suppressfloats[t]
\begin{figure}[t]
\centering
\includegraphics[width=\columnwidth]{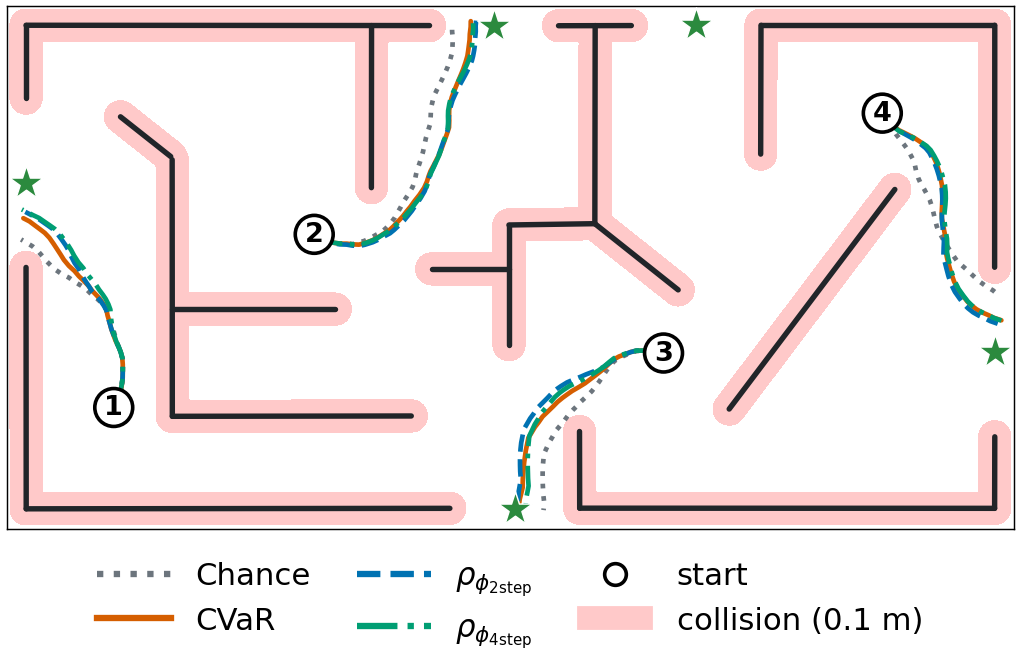}
\caption{Paths generated by the policies trained under different risk constraints. From different initial poses (numbered circles), the chance-constrained policy came closest to the walls. The other policies kept a safer distance from the walls.}
\label{fig:trajectory}
\end{figure}

Given a spectral risk constraint, we choose $K$ and construct $\bar\phi_K$ by~\eqref{eq:upper-step}. Proposition~\ref{prop:step} then reformulates the constraint with $\bar\phi_K$. A simple choice for $\phi_{\mathrm{lin}}$ is $K=2$, which gives
\begin{equation}
\phi_{\mathrm{2step}}(u)=\begin{cases}
1, & 0\le u<1/2,\\
2, & 1/2\le u\le1.
\end{cases}
\label{eq:two-step}
\end{equation}

The spectrum $\phi_{\mathrm{2step}}$ is shown in Figure~\ref{fig:spectra}. The reformulation of $\rho_{\phi_{\mathrm{2step}}}(L)\le\beta$ is given by the $K$-step row of Table~\ref{tab:spectral} with $K=2$.




\section{Case study}
\label{sec:case-study}

In this section, we study how the choice of risk measure affects the safety and performance of the learned policy. We consider a robot maze escape scenario under actuation uncertainty. We train policies under a chance constraint, CVaR constraints, and spectral risk constraints with two different spectra. We compare the policies in terms of the reward, the safety rate, and the distribution of the safety loss.

\subsection{Experimental setup}
\label{sec:exp-setup}

A differential-drive robot starts at a random pose in a $3\times6$\,m maze  as shown in Figure~\ref{fig:trajectory}. The robot aims to leave the maze through one of five exits within a horizon of $T=200$ stages. The reward consists of an escape reward, a reward for progress toward the exit, a penalty for each stage the robot spends in the maze, and a penalty for changes of the input. A collision occurs when the robot comes within $\delta_c=0.1$\,m to a wall. The safety rate is the fraction of episodes without a collision.

The uncertainty comes from the actuation. The inputs of the robot are the wheel inputs $(p^{\mathrm{right}},p^{\mathrm{left}})$, which determine its linear and angular velocities as follows.
\[
\begin{aligned}
v&=\tfrac{R_w}{2}\big(k^{\mathrm{right}}p^{\mathrm{right}}+k^{\mathrm{left}}p^{\mathrm{left}}\big),\\
\omega&=\tfrac{R_w}{W}\big(k^{\mathrm{right}}p^{\mathrm{right}}-k^{\mathrm{left}}p^{\mathrm{left}}\big),
\end{aligned}
\]
where $R_w$ is the wheel radius, $W$ is the axle width, and $k^{\mathrm{left}}$ and $k^{\mathrm{right}}$ are the left and right wheel gains. In practice, the wheel gains vary between motors and the floor surfaces. To model this uncertainty, we sample $k^{\mathrm{left}}$ and $k^{\mathrm{right}}$ uniformly from $[40,60]$ at each stage.

Let $\delta_t$ be the distance to the nearest wall. With a margin $r=0.3$\,m, the violation amount is $b(x_t,a_t)=\min\{1,((r-\delta_t)/(r-\delta_c))_+\}$. It equals $1$ at a collision. The augmented state $z_t$ follows~\eqref{eq:cvar-augmentation}. The loss $L=z_T\in[0,1]$ is the normalized depth by which the robot entered the safety margin. We imposed the following four risk constraints and their reformulations are summarized in Table~\ref{tab:spectral}.
\begin{itemize}[leftmargin=1.1em,itemsep=1pt,topsep=2pt]
\item \emph{CVaR constraint}: $\operatorname{CVaR}_{0.8}(L)\le0.5$.
\item \emph{Two-step spectral risk constraint}: $\rho_{\phi_{\mathrm{2step}}}(L)\le0.5$ with $\phi_{\mathrm{2step}}$ defined as in~\eqref{eq:two-step}.
\item \emph{Four-step spectral risk constraint}: $\rho_{\phi_{\mathrm{4step}}}(L)\le0.5$ with $\phi_{\mathrm{4step}}(u)=\frac12\sum_{k=1}^{4}\ind{u\ge(k-1)/4}$.
\item \emph{Chance constraint}: $\bbP(L=1)\le0.01$ limits the collision probability. It uses the binary collision indicator as the loss, as in Table~\ref{tab:spectral}.
\end{itemize}
The step spectra $\phi_{\mathrm{2step}}$ and $\phi_{\mathrm{4step}}$ are the approximations of $\phi_{\mathrm{lin}}$. By Proposition~\ref{prop:approx}, both constraints enforce $\rho_{\phi_{\mathrm{lin}}}(L)\le0.5$.

We reformulated each risk constraint with Proposition~\ref{prop:step}. This yields a constrained Markov decision process~\eqref{eq:value-problem}. We used the Lagrangian variant of proximal policy optimization~\cite{Ray2019SafeRLBenchmark}, a standard baseline for constrained Markov decision processes. We trained a policy for each problem with $5$ random seeds for $2\times10^8$ environment steps. The actor and critic networks have two hidden layers of $256$ units.

%

\begin{figure*}[t]
\centering
\includegraphics[width=0.95\textwidth]{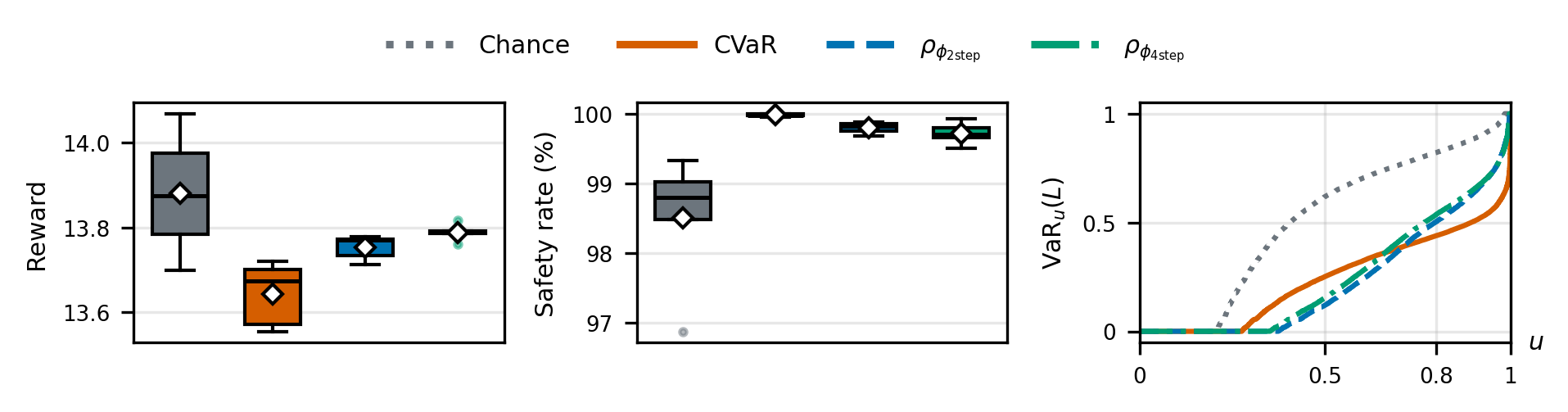} \vspace{-3mm}
\caption{Reward (left) and safety rate (middle) of the trained policies. Each box summarizes $20\,000$ test episodes. The right panel shows the Value at Risk of $L$ at each quantile $u \in [0,1]$ over $20\,000$ test episodes. }
\label{fig:risk}
\end{figure*}

\subsection{Results}
\label{sec:results}

We evaluated each policy on the same $4000$ test episodes per seed. Figure~\ref{fig:trajectory} shows the paths from four initial poses. From every initial pose, the chance-constrained policy came closest to the walls. The other policies kept a larger distance. Figure~\ref{fig:risk} compares the trained policies. The chance-constrained policy attained the highest reward and the lowest safety rate. The CVaR-constrained policy attained the highest safety rate and the lowest reward. The policies under the spectral risk constraints lie in between.

The right panel of Figure~\ref{fig:risk} shows the quantile function $u\mapsto\operatorname{VaR}_u(L)$. At every level $u$, the policy trained under chance constraints had the highest $\operatorname{VaR}_u(L)$. The CVaR spectrum places all its weight on the levels $u\ge0.8$. Its policy empirically attained the lowest $\operatorname{VaR}_u(L)$ for $u\ge0.8$. The spectral risk measures spread their weight over all levels $u$. Their policies attained a higher $\operatorname{VaR}_u(L)$ for $u\ge0.8$ than the CVaR-constrained policy. A CVaR constraint is thus suitable for constraining severe violations on the tail of the loss distribution. 

Compared with the chance constraint, the spectral risk constraints increased the safety rate. They gained higher reward than the CVaR constraint. The spectrum thus sets the trade-off between safety and reward.

The four-step spectral risk constraint attained a higher reward and a lower safety rate than the two-step one in Figure~\ref{fig:risk}. This agrees with Proposition~\ref{prop:approx}(c). More steps give a smaller approximation error and thus a less conservative constraint.

\begin{remark}[Choice of the risk measure]
Among the risk measures we studied, a chance constraint yields the highest reward but the lowest safety. A CVaR constraint attains the smallest losses in the upper tail. A spectral risk constraint attains smaller losses at low quantiles and a higher reward than CVaR. In our case study, the loss is bounded by $1$. The right panel of Figure~\ref{fig:risk} shows that even the chance constraint keeps the upper quantiles of the loss below $1$. Constraining the tail loss thus brings limited benefit. For an unbounded loss, such as a financial loss, the upper quantiles under a chance constraint can be arbitrarily large. A risk measure with large weights on the upper quantiles is then expected to be more important.
\end{remark}

\section{Conclusion}
\label{sec:conclusion}

This work studied a unified approach to risk-constrained reinforcement learning. We showed that, through state augmentation, a spectral risk constraint can be reformulated as a constraint on an expected cost when its spectrum is a finite step function. We also showed that any spectral risk measure can be conservatively approximated by a finite-step spectrum. With this reformulation, the risk-constrained problem can be tractably solved by standard constrained reinforcement learning algorithms. In a case study of robot maze escaping under actuation uncertainty, CVaR and spectral risk constraints induce safer policies than the chance constraint. The spectral risk constraints attained a higher reward at a similar safety level compared to the CVaR constraint. Future work includes developing more general and verifiable conditions under which the risk-constrained problem can be tractably reformulated.

\section*{Acknowledgment}
The authors thank Dr.~Kyriakos Lotidis, SYCAMORE Lab, EPFL, for insightful discussions and feedback on the writing.

\bibliographystyle{IEEEtran}
\bibliography{main}
\end{document}